\documentclass{article}
\usepackage{iclr2027_conference,times}
\usepackage[T1]{fontenc}
\usepackage{microtype}
\usepackage{amsmath}
\usepackage{booktabs}
\usepackage{float}
\usepackage{graphicx}
\usepackage{xcolor}
\usepackage[hidelinks]{hyperref}
\usepackage{url}
\newcommand{\doi}[1]{doi: \href{https://doi.org/#1}{\nolinkurl{#1}}}

\newif\ifpreprint
\preprinttrue
\ifpreprint\iclrfinalcopy\fi
\newcommand{\codelink}{\ifpreprint\url{https://github.com/Mister-Raggs/distill-physics-iq}\else an anonymous
repository in the supplementary material\fi}
\newcommand{\theauthors}{\ifpreprint author\else authors\fi}

\newcommand{\ci}[2]{[\ensuremath{#1}, \ensuremath{#2}]}

\title{Different Students, Different Physics:\\Teacher--Student Comparisons on Physics-IQ Verified}
\author{Raghav Kachroo\thanks{Work done independently.}\\
University of California, San Diego\\
\texttt{rkachroo@ucsd.edu}}

\begin{document}
\maketitle
\ifpreprint\lhead{Preprint}\fi

\begin{abstract}
Few-step distillation makes large video models more practical to deploy, but its effect on physical prediction is unclear. Physics in 2-Steps reports a LightX2V Wan~2.1 student scoring 6.8 points above its teacher on the original Physics-IQ benchmark. We compare teacher and student inference configurations for two generations of Wan image-to-video models on Physics-IQ Verified, using analysis rules specified before each experimental phase, repeated generation runs, and a paired bootstrap over the benchmark's 66 physical setups.
On Wan2.2-I2V-A14B, the four-step student scores 0.65 points above its 40-step teacher (95\% CI $-1.04$ to $+2.28$; four runs each), an inconclusive result under our decision rule. On Wan2.1-I2V-14B, the full distilled model scores 3.29 points below its teacher ($-6.30$ to $-0.20$), and 3.81 points below it under the official teacher sampling shift. In an exploratory single-run evaluation, the rank-64 LoRA distributed in the same repository scores 4.63 points above the full distilled model ($+3.42$ to $+5.98$); this LoRA file is byte-identical to the low-noise-expert LoRA of the Wan~2.2 student, and its tensor layout matches Wan~2.1: 290 image-branch tensors go unused in Wan~2.2. Which student checkpoint is used is therefore a plausible explanation for part of the discrepancy with the previously reported gain.
We also characterize benchmark uncertainty. The three camera views of each setup are strongly correlated (design effects 2.53--2.80; an effective sample size of about 73 of 198 clips), and across the six four-run entry pairs we evaluated, the median paired 95\% confidence-interval half-width is 3.27 points (3.35 excluding the Wan~2.2 teacher--student pair), larger than many gaps on the public leaderboard. Finally, the benchmark's motion masks show far more persistent late-clip motion in all four primary generated configurations than in real videos.
\end{abstract}

\section{Introduction}

Few-step distilled students are increasingly used in place of their many-step teachers: on our hardware, a 4-step Wan student generates a clip 4.9--16$\times$ faster than its 40-step teacher (Appendix~\ref{app:runtime}). Whether distillation changes a model's physical predictions is therefore a question of both practical and scientific interest.

Physics-IQ~\citep{motamed2026physicsiq,radsch2026verified} measures physical prediction on real footage: given the frames before an event, a model continues the video, and its motion is compared with what really happened. Physics in 2-Steps~\citep{han2026twosteps} reports, as baselines in its Table~1, a Wan~2.1 14B teacher at 20.9 and its LightX2V 4-step student at 27.7 on the original benchmark. The $+6.8$-point difference is calculated from these baselines; it is not the paper's main claim, it comes from one run, and the paper does not say which student file was used.

We ask three questions. We specified the analysis rules before each experimental phase and documented later changes as dated amendments (Appendix~\ref{app:prereg}).
\begin{enumerate}
  \item Does a distilled 4-step student score differently from its teacher on Physics-IQ Verified, on two model generations (Wan~2.2 and Wan~2.1)?
  \item How large must a difference between two Verified scores be for a paired confidence interval to exclude zero?
  \item How do the generated videos move compared with real ones, as the benchmark's own motion masks see it?
\end{enumerate}

\paragraph{Contributions.}
\begin{itemize}
  \item \textbf{Teacher--student comparisons on two model generations.} On Wan~2.2 the student scores $+0.65$ \ci{-1.04}{+2.28} against its teacher, inconclusive under our rule. On Wan~2.1 the full distilled model scores 3.3--3.8 points lower. A second Wan~2.1 student checkpoint, a LoRA from the same repository, scores 4.6 points above the full model, so the direction of the estimated teacher--student difference depends on which student is used.
  \item \textbf{A checkpoint-dependent discrepancy with the published $+6.8$.} With the LoRA checkpoint the Original-score difference is $+2.6$ to $+3.4$; with the full model it is $-1.2$ to $-2.0$. The rest of the published gap is unexplained.
  \item \textbf{Uncertainty in Physics-IQ Verified.} Correlated camera views cut the effective sample size to about 73 clips; across the six four-run entry pairs we evaluated, the median paired 95\% confidence-interval half-width is 3.27 points and the median difference detectable with 80\% power is 4.67 points (3.35 and 4.79 excluding the Wan~2.2 teacher--student pair).
  \item \textbf{A motion audit.} All four primary generated configurations keep moving late in the clip, far more often than real videos; the Wan~2.2 student moves over less of the frame than its teacher, while the Wan~2.1 full student moves for longer.
\end{itemize}

\section{Related work}

\paragraph{Physics-IQ and Physics-IQ Verified.} Physics-IQ~\citep{motamed2026physicsiq} scores video continuations of 66 real physical experiments, each filmed from three views, by comparing motion masks of generated and real videos (spatial, spatiotemporal and weighted-spatial IoU, plus MSE), normalized by the variation between two real takes. Physics-IQ Verified~\citep{radsch2026verified} revises prompts, corrects ground-truth artifacts and adds a clipped aggregation. Its uncertainty analysis resamples which of four runs each video comes from; it does not resample setups, model the correlation between views, or put intervals on differences between models. The leaderboard~\citep{physiq2026repo} reports mean $\pm$ SD over runs.

\paragraph{Few-step sampling and physics.} Physics in 2-Steps~\citep{han2026twosteps} finds that sampling a model with very few steps can raise Physics-IQ, and proposes PhaseLock. Its Table~1 lists the Wan~2.1 teacher (20.9) and a LightX2V 4-step student (27.7). \citet{li2026dispersion} attribute few-step gains on Physics-IQ to a ``dispersion premium'': because each sample is scored against a single recording, single-sample scores reward lower spread across samples, including suppressed uncertain motion. They also evaluate the full LightX2V Wan~2.1 student on the original benchmark and find no gain over its 50-step teacher.

\paragraph{Distilled video students.} The students we test come from LightX2V~\citep{lightx2v}: DMD2-style~\citep{yin2024dmd2} 4-step distillations of Wan~\citep{wan2025,wan22} without classifier-free guidance; the Wan~2.1 repository describes training with a modified Self Forcing~\citep{huang2025selfforcing} pipeline and ships both a full distilled model and a rank-64 LoRA. Other accelerated video-generation and consistency-distillation approaches~\citep{zheng2026rcm,zhang2025turbodiffusion} report quality close to their teachers on visual benchmarks, rather than dedicated physics benchmarks.

\paragraph{Motion in distilled students.} Distribution-matching students are reported to lose motion range and collapse temporally~\citep{you2026avd} and to suppress interaction motion in robotics~\citep{xu2026dymd}. Our motion audit measures motion on Physics-IQ's own masks.

\section{Setup}

All arms run through LightX2V (commit \texttt{58b8e25}) on one NVIDIA L40S, with each release's published settings (Table~\ref{tab:arms}; exact checkpoints, revisions and hashes in Appendix~\ref{app:provenance}).

\begin{table}[t]
\centering\small
\caption{Arms. Wan~2.2: Wan2.2-I2V-A14B (two experts); Wan~2.1: Wan2.1-I2V-14B-480P. CFG: classifier-free guidance scale (per expert for Wan~2.2); shift: flow-matching sample shift. The Wan~2.2 teacher uses its official settings; for Wan~2.1, shift 5 is LightX2V's setting and 3.0 the official 480p one. Students use DMD2 timesteps and no CFG. LoRAs are rank 64.}
\label{tab:arms}
\begin{tabular}{@{}lllll@{}}
\toprule
Model & Arm & Weights & Sampler & Runs \\
\midrule
Wan~2.2 & Teacher & Wan-AI release & 40 steps, CFG 3.5, shift 5 & 4 \\
Wan~2.2 & Student & + LightX2V 4-step LoRAs, both experts & 4 steps, shift 5 & 4 \\
Wan~2.1 & Teacher & Wan-AI release & 40 steps, CFG 5, shift 5 & 2 \\
Wan~2.1 & Teacher, shift 3.0 & same & 40 steps, CFG 5, shift 3.0 & 2 \\
Wan~2.1 & Full student & LightX2V full distilled model & 4 steps, shift 5 & 2 \\
Wan~2.1 & LoRA student & teacher + LoRA, same repository$^{*}$ & 4 steps, shift 5 & 1 \\
\bottomrule
\end{tabular}
\par\smallskip\footnotesize $^{*}$Byte-identical to the Wan~2.2 student's low-noise-expert LoRA (Appendix~\ref{app:provenance}).
\end{table}

\paragraph{Protocol.} Inputs are the benchmark's switch frames and the first 198 take-1 best-practice prompts (\texttt{descriptions\_base.csv}). Videos are 81 frames at 16\,fps and 832$\times$464, trimmed to exactly 5\,s (80 frames). Each clip's seed is $1000 \times \text{run} + \text{scenario id}$, shared by every arm, so runs are seed-matched across arms. The DMD2 timesteps are 1000, 750, 500 and 250. All arms use PyTorch SDPA attention (FlashAttention-2 path). On one test clip (Wan~2.2 student, scenario 0001), block-wise CPU offload produced output byte-identical to whole-expert offload; we did not repeat this check on other clips or arms.

\paragraph{Scoring.} We use the official scorer's Verified score~\citep{physiq2026repo}. Per-clip scores are recomputed with the scorer's own \texttt{IQTable} and reproduce every official score exactly. As external checks, our Wan~2.2 teacher ($33.19 \pm 0.68$) is within one point of its leaderboard entry ($32.2 \pm 0.6$), and two public submissions rescored on our setup reproduce their published means to within 0.02 points (45.86 vs 45.84; 44.00 vs 44.00).

\paragraph{Statistics.} The unit of analysis is the physical setup: 198 clips are 66 setups $\times$ 3 views. Each clip's score is averaged over an arm's runs, then over the three views; confidence intervals are percentile intervals from 10{,}000 paired bootstrap resamples of setups~\citep{efron1993bootstrap,cameron2015cluster}. Clip-level seed variation enters through each setup's observed difference. As a sensitivity analysis we also resample runs within setups, jointly across seed-matched arms; this increases estimated standard errors by 3--26\% without changing any contrast classification (Appendix~\ref{app:twostage}). This nested resampling is a sensitivity analysis rather than a calibrated variance decomposition; with only two to four runs per arm, seed-level variance cannot be estimated separately with much precision. With a smallest effect of interest of 2.0 points, we classify a contrast as a \emph{difference} when its 95\% CI excludes 0 and $|\Delta| \geq 2$, \emph{practical equivalence} (``no difference'' in the code) when the CI lies inside $\pm 2$, and \emph{inconclusive} otherwise. A difference under this rule indicates a nonzero effect with a practically relevant point estimate, not necessarily an effect whose entire confidence interval exceeds the practical threshold. The rule borrows the logic of equivalence testing~\citep{lakens2017equivalence} but is not a formal two one-sided tests procedure. Unless otherwise stated, confidence intervals are contrast-wise and are not adjusted for multiplicity.

\section{Results I: student versus teacher}

\begin{figure}[t]
\centering
\includegraphics[width=\linewidth]{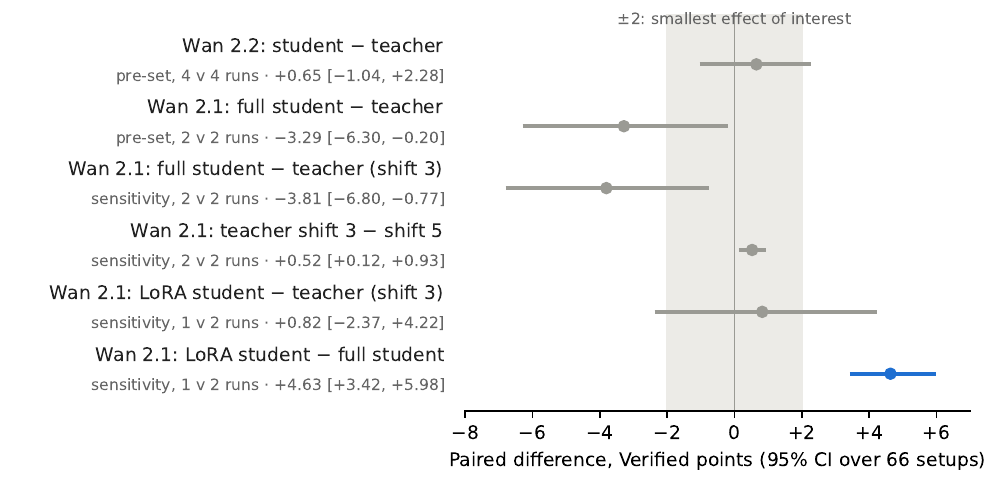}
\caption{Paired differences in Physics-IQ Verified score with 95\% CIs from a bootstrap over the 66 setups. The shaded band is the smallest effect of interest ($\pm 2$). Highlighted: the two student checkpoints in LightX2V's Wan~2.1 repository.}
\label{fig:contrasts}
\end{figure}

The Wan~2.2 student is within the range our rule leaves undecided, the Wan~2.1 full student falls below its teacher, and the two Wan~2.1 student checkpoints differ from each other by more than either primary teacher--student point estimate (Figure~\ref{fig:contrasts}, Table~\ref{tab:scores}).

\begin{table}[t]
\centering\small
\caption{Scores per arm. Verified: mean $\pm$ SD over runs. Original: mean over runs.}
\label{tab:scores}
\begin{tabular}{@{}lccc@{}}
\toprule
Arm & Runs & Verified & Original \\
\midrule
Wan~2.2 student & 4 & $33.84 \pm 0.51$ & 31.85 \\
Wan~2.2 teacher & 4 & $33.19 \pm 0.68$ & 30.21 \\
Wan~2.1 LoRA student & 1 & 28.20 & 26.27 \\
Wan~2.1 teacher, shift 3.0 & 2 & $27.38 \pm 0.73$ & 23.64 \\
Wan~2.1 teacher, shift 5.0 & 2 & $26.86 \pm 0.60$ & 22.88 \\
Wan~2.1 full student & 2 & $23.57 \pm 0.23$ & 21.66 \\
\bottomrule
\end{tabular}
\end{table}

\paragraph{Wan~2.2.} The student scores $+0.65$ points above its teacher \ci{-1.04}{+2.28}, higher on 37 of 66 setups. Because the interval includes 0 and extends past $+2$, the result is inconclusive under our rule. The interval does exclude a student deficit larger than about 1.0 point (1.2 with run resampling). Four runs narrowed the interval only from $\pm 2.1$ to $\pm 1.7$, because most of its width comes from setup-to-setup differences.

\paragraph{Wan~2.1.} The full distilled model scores 3.29 points below its teacher \ci{-6.30}{-0.20}, lower on 43 of 66 setups: a difference under our rule. The difference persists against the teacher at the official shift 3.0 ($-3.81$ \ci{-6.80}{-0.77}); the shift itself moves the teacher by $+0.52$ \ci{+0.12}{+0.93}. In an exploratory single run, the LoRA checkpoint from the same repository scores 4.63 points above the full model \ci{+3.42}{+5.98}, higher on 57 of 66 setups; against the shift-3.0 teacher it is inconclusive ($+0.82$ \ci{-2.37}{+4.22}). The LoRA has one run and the other arms two; restricted to the seed-matched first run, the contrast classifications are unchanged (LoRA $-$ full student $+4.47$ \ci{+3.16}{+5.99}; LoRA $-$ shift-3.0 teacher $+1.34$ \ci{-2.11}{+5.06}; Appendix~\ref{app:twostage}). The repository does not say whether the LoRA was extracted from the full model or trained separately. LightX2V states that the low-noise expert of its Wan~2.2 distillation ``still adopts the old Wan2.1 LoRA''~\citep{lightx2v2026moe}; we confirm that the file is byte-identical to the Wan~2.2 student's low-noise-expert LoRA, and it includes adapters for Wan~2.1's CLIP image branch, which Wan~2.2 lacks (Appendix~\ref{app:provenance}). We therefore treat the two Wan~2.1 students as different students, not as two encodings of one distillation.

\paragraph{The published $+6.8$.} On the Original score, which Physics in 2-Steps used, the LoRA student scores $+2.63$ (shift 3.0 teacher) to $+3.39$ (shift 5.0) above our teachers, and the full student $-1.22$ (shift 5.0) to $-1.98$ (shift 3.0); \citet{li2026dispersion} likewise find no official-score gain for the same full student. The LoRA configuration recovers roughly half of the published difference in our evaluation. Their teacher score (20.9) is also lower than ours (22.88 and 23.64), for reasons we cannot determine. The remainder could come from prompts, ground truth, resolution, scheduler settings, checkpoint versions or seeds; checkpoint choice is one plausible contributor, not a demonstrated cause.

\paragraph{Where versus when.} Wan~2.2's first run suggested a student better at where things move (Spatial IoU $+4.40$) and worse at when (Spatiotemporal IoU $-4.21$). Tested on runs 2--4 only, using 97.5\% confidence intervals, the pattern was not confirmed: Spatial $+3.05$ \ci{-0.33}{+6.44}, Spatiotemporal $-2.77$ \ci{-5.75}{+0.01}. On Wan~2.1 the full student is lower on both (Spatial $-3.39$ \ci{-9.12}{+1.98}, Spatiotemporal $-3.72$ \ci{-7.13}{-0.35}). Exploratory, one run: the Wan~2.1 LoRA student exhibits a similar sub-score pattern to the Wan~2.2 student (Spatial $+3.29$, Spatiotemporal $-3.10$, both intervals crossing 0). The two LoRA-based students exhibiting this pattern share the same low-noise LoRA file; whether this shared adapter contributes to the pattern remains untested.

\section{Results II: how precise is Physics-IQ Verified?}

\begin{figure}[t]
\centering
\includegraphics[width=\linewidth]{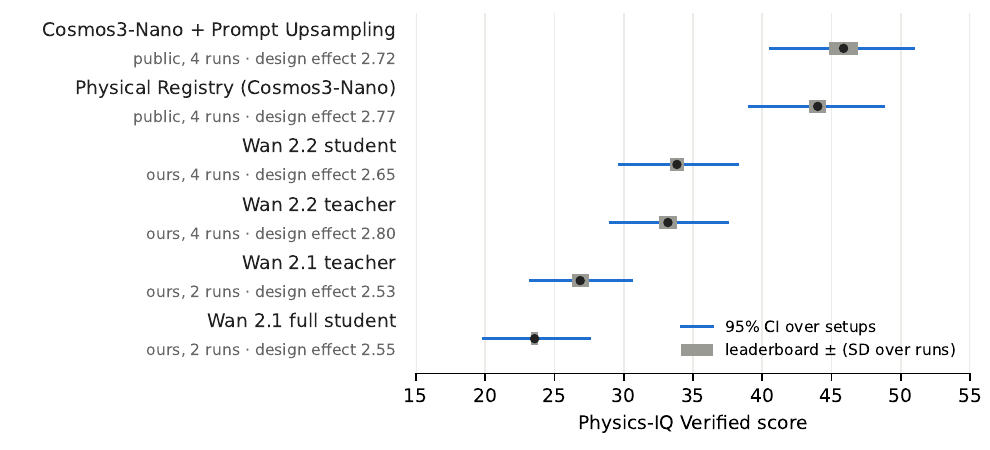}
\caption{Each entry's mean Verified score with the leaderboard's $\pm$ (SD over runs, grey) and a 95\% CI from a bootstrap over the 66 setups (blue). Public runs: Hugging Face datasets \texttt{deepkyu/cosmos3-physicsiq-verified-i2v-prompt-upsampling} and \texttt{GrainSack/WPM-PhysicsIQ}, rescored with the official scorer.}
\label{fig:uncertainty}
\end{figure}

Across the six evaluated pairs of four-run entries, the median normal-approximation 95\% CI half-width is 3.27 points, corresponding to an approximate 80\%-power detectable difference of 4.67 points; excluding the Wan~2.2 teacher--student pair, whose scores move together, the medians are 3.35 and 4.79 (Figure~\ref{fig:uncertainty}).

\paragraph{The views are not independent.} For every entry the design effect~\citep{kish1965survey} (variance of the setup-clustered mean over the variance if all 198 clips were independent) is 2.53--2.80, so the 198 clips carry about the information of 71--78 independent ones for this statistic. The leaderboard's $\pm$ counts only seed noise across runs, so it describes how repeatable a score is on these 66 setups. The setup bootstrap instead asks how much a score depends on which setups are included. It treats the setups as exchangeable; because Physics-IQ's experiments are curated rather than randomly sampled from a defined population of physical events, its intervals should not be read as guarantees of generalization to arbitrary physical phenomena.

\paragraph{Comparisons on the same setups are tighter, but often still wide relative to leaderboard gaps.} Pairing on the shared setups cancels much of the setup-to-setup variation. We report the normal-approximation half-width of the paired 95\% CI, $1.96 \times$ the bootstrap SD of the difference, and the difference detectable with 80\% power at a two-sided 5\% level, $(1.96 + 0.84) \times$ that SD. For the Wan~2.2 teacher and its own student, whose scores move together scene by scene, these are 1.64 and 2.34 points. For the five other pairs of four-run entries they are 2.59--3.60 (median 3.35) and 3.70--5.14 (median 4.79); over all six four-run pairs the medians are 3.27 and 4.67. Across all 15 pairs of the six entries in Figure~\ref{fig:uncertainty}, the 14 other than the Wan~2.2 teacher--student pair give half-widths of 2.42--3.71; the Wan~2.1 shift-3.0 teacher and LoRA student are not part of the precision study. The pairs share entries, so these are not independent estimates.

\paragraph{What that means for the leaderboard.} Cosmos3-Nano with prompt upsampling and Physical Registry, both built on Cosmos3-Nano, are listed 1.84 points apart ($45.84 \pm 1.09$ and $44.00 \pm 0.60$); on the same setups their difference is $+1.86$ \ci{-0.62}{+4.53}. On the image-to-video leaderboard seven entries fall between 31.8 and 34.8. These gaps are smaller than the typical half-width observed in our evaluated comparisons, suggesting that much of the leaderboard ordering may be statistically unresolved; we did not compute paired intervals for those entries, and closely related models can be distinguishable at smaller gaps.

\section{Results III: how the generated videos move}

In the median real clip, motion is over within about a second; in all four primary generated configurations, the median clip is still moving near the end of the 5-second clip. We read the binary motion masks produced by the official scorer for every clip and compare each with the real video of the same scenario. A frame counts as moving when its mask covers at least 0.1\% of the image; a robustness check repeats this at 1\% (Table~\ref{tab:motion}).

\begin{table}[t]
\centering\small
\caption{Motion statistics from the scorer's masks; medians per clip (all runs of the four primary arms).}
\label{tab:motion}
\resizebox{\linewidth}{!}{%
\begin{tabular}{@{}lccccc@{}}
\toprule
 & Real & \multicolumn{2}{c}{Wan~2.2} & \multicolumn{2}{c}{Wan~2.1} \\
\cmidrule(lr){3-4}\cmidrule(l){5-6}
 & & student & teacher & full student & teacher \\
\midrule
Area that moves at any time (\% of frame) & 6.8 & 9.4 & 12.0 & 20.3 & 14.9 \\
Last moving frame, $\geq$0.1\% (of 80) & 33 & 79 & 77 & 79 & 79 \\
Last moving frame, $\geq$1\% & 14.5 & 76 & 72 & 79 & 76.5 \\
Moving frames, $\geq$1\% & 5 & 34 & 43 & 62 & 48.5 \\
\bottomrule
\end{tabular}}
\end{table}

\begin{figure}[t]
\centering
\includegraphics[width=\linewidth]{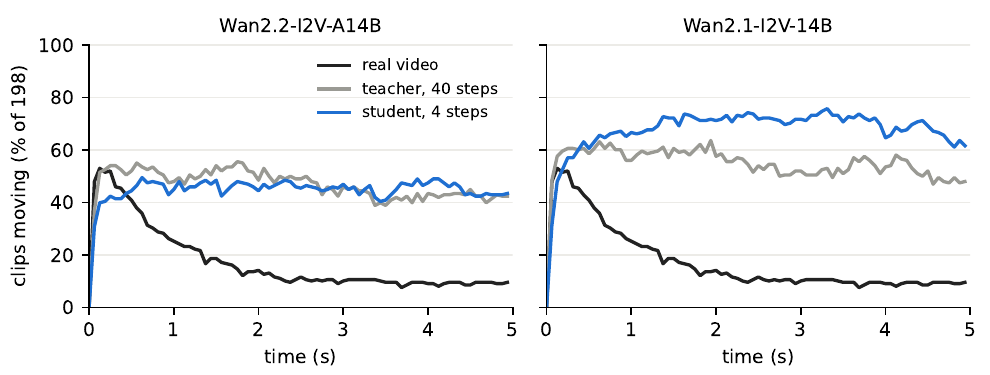}
\caption{Share of the 198 clips whose motion mask covers at least 1\% of the frame, per frame (run 1 of each arm). The prevalence of real motion declines sharply during the first two seconds; generated motion does not.}
\label{fig:motion}
\end{figure}

\paragraph{Generated motion persists.} At the 1\% level, the median real clip moves for about 5 frames and stops by frame 15; the medians of the generated configurations are 34--62 moving frames and a last moving frame of 72--79. The persistence remains at the higher threshold, so it is not solely due to small-area mask activations; it may still include camera motion, lighting change or texture instability. Over time (Figure~\ref{fig:motion}), the share of real clips with at least 1\% of the frame moving falls from 41\% at 0.5\,s to 10\% at 3\,s, while in each generated configuration it stays between 43\% and 72\% to the end of the clip. Persistent motion after the real event has ended can reduce spatiotemporal overlap and contribute to lower benchmark scores.

\begin{figure}[!tbp]
\centering
\includegraphics[width=0.9\linewidth]{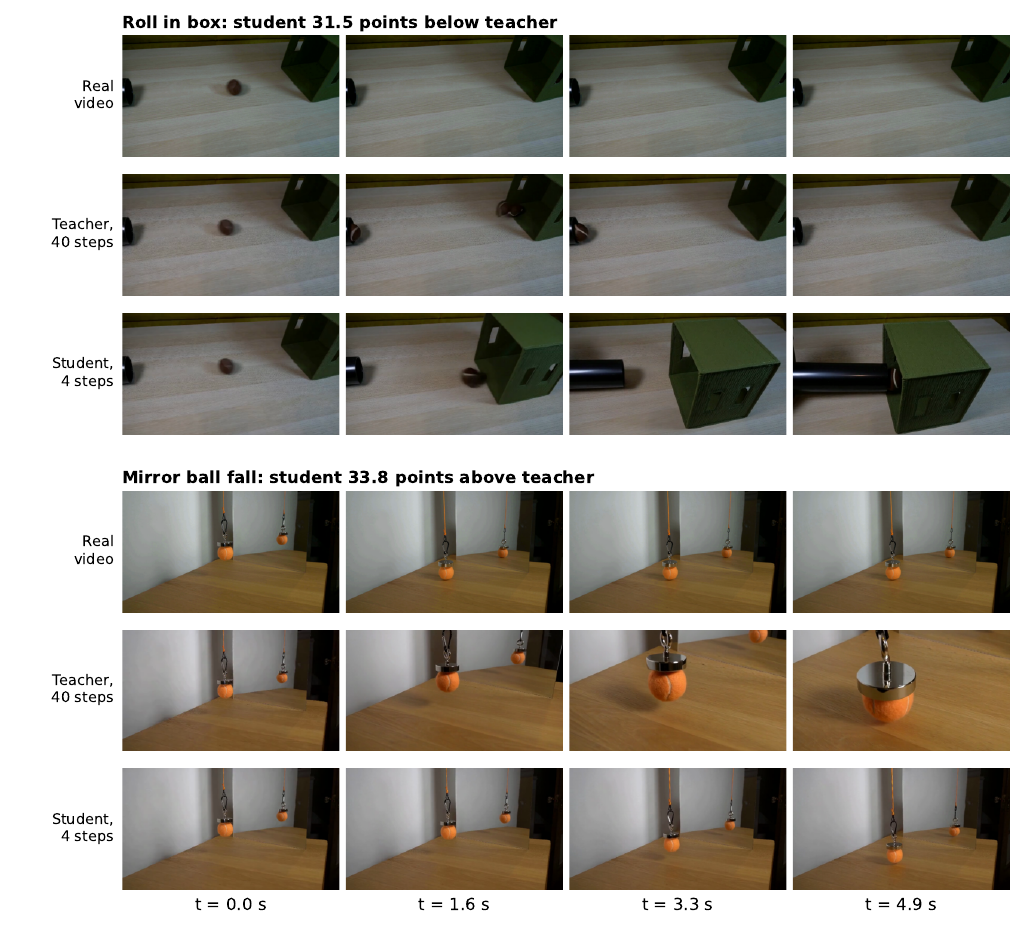}
\caption{Frames from the setups with the most negative and the most positive paired difference (student minus teacher, runs 1--2) between the Wan~2.1 full student and its teacher (frames from run 1; for each, the camera view with the largest gap). Chosen by rule, not by eye. The top row of each setup is the real test video (take 1, scaled to the generated size), whose camera does not move. In both setups, the lower-scoring configuration zooms in: the student on the box, the teacher on the ball.}
\label{fig:examples}
\end{figure}

\paragraph{The students exhibit different motion patterns.} Paired per setup, the Wan~2.2 student moves over less of the frame than its teacher ($-3.90$ percentage points of frame area \ci{-5.19}{-2.66}). The Wan~2.1 full student moves for longer ($+7.94$ frames \ci{+4.77}{+11.40}) and over a larger estimated moving area ($+2.81$ percentage points \ci{-0.87}{+6.43}, crossing 0). In both pairs, the configuration with more motion scores lower. Two expectations we wrote down beforehand were wrong: the Wan~2.2 student moves less, not more, and the Wan~2.1 teacher's zooming camera did not give it a larger moving area than its student. The Wan~2.2 student's smaller moving area is consistent with the suppression of uncertain motion that \citet{li2026dispersion} report for few-step sampling; the Wan~2.1 full student does not show it.

\paragraph{The largest score gaps coincide with camera motion.} In the setups with the most negative and the most positive paired difference between the Wan~2.1 full student and its teacher, chosen by rule (Figure~\ref{fig:examples}), the configuration that zooms in scores about 30 points lower; in the real videos the camera stays fixed. A camera move changes most pixels, so the motion mask fills the frame. We did not measure camera motion across all clips or run a stabilization ablation; this is an observation, not a causal result.

These are descriptions. The masks are the same ones the score is computed from, so motion and score are not independent measurements.

\section{Discussion and limitations}

``Distilled students are better (or worse) at physics'' is not a property of distillation alone: the estimated effect of switching from a teacher to a distilled inference configuration depends on the model generation and, within Wan~2.1, on the student checkpoint.

\paragraph{What practitioners can take from this.} On this benchmark, the Wan~2.2 student's difference from its teacher had a 95\% setup-bootstrap lower bound of $-1.04$ points, while it generated clips 4.9$\times$ faster; the Wan~2.1 full student, 16$\times$ faster, scored about 3--4 points lower; the Wan~2.1 LoRA student had a higher point estimate than its teacher in its single run. A claimed physics gain or loss from distillation should name the exact student file and report an interval over setups.

\paragraph{What benchmark users can take from this.} Report a Verified score with an interval that resamples setups, not only the SD over runs, and compare models with paired intervals on the same setups. Across the six four-run pairs we evaluated, the median paired CI half-width was 3.27 points (3.35 without the Wan~2.2 teacher and its own student, whose pair alone was 1.64), and the estimated median detectable difference at 80\% power is 4.7 points (4.8).

\paragraph{Limitations.}
\begin{itemize}
  \item We compare complete teacher and student inference configurations; we do not isolate distillation from the changes in step count, guidance and sampling schedule that come with it. Physics in 2-Steps lacks the same control.
  \item Two model generations from one lab, and students from one distillation source (LightX2V); consistency-distilled students are untested.
  \item The setup bootstrap treats each setup's observed difference as one draw, and the 66 curated setups as exchangeable. Resampling runs as well increases estimated standard errors by 3--26\% without changing any classification, but with two to four runs per arm it is a sensitivity check, not a calibrated estimate of seed-level variance. The single-run LoRA arm's run-to-run spread cannot be estimated.
  \item Analysis plans were amended during the study: after the inconclusive first Wan~2.2 run we fixed a total of four runs, and the Wan~2.1 shift-3.0 teacher and LoRA student were added after seeing the main Wan~2.1 estimate. They are reported as such (Appendix~\ref{app:prereg}); the data-dependent choice to add runs means nominal interval coverage is approximate.
  \item The relation between the two Wan~2.1 student checkpoints is not documented by their publisher.
  \item Our account of the published $+6.8$ is partial and inferential: the paper does not name its student file, and its protocol differs from ours.
  \item All arms run at 480p (832$\times$464 as LightX2V sizes it), on one benchmark, with best-practice prompts only.
  \item The precision estimates use the six entries in Figure~\ref{fig:uncertainty}, two of them public; additional entries and runs would better characterize their variability.
  \item Motion is measured with the same masks the score uses, so the two are not independent.
\end{itemize}

\subsection*{AI use statement}
An AI coding assistant (Claude, Anthropic) wrote much of the experiment and analysis code and drafted parts of the text under the \theauthors' direction. The \theauthors\ designed the study, specified its analysis rules before each experimental phase, and reviewed all code, results and text, and take\ifpreprint s\fi\ full responsibility for the content.

\subsection*{Reproducibility statement}
Code, the analysis plans with their dated amendments, per-clip score tables and analysis receipts are available at \codelink; rerunning the analyses from the released score tables, in a clean checkout of the repository, reproduces every reported interval exactly. Checkpoints, revisions and hashes are in Appendix~\ref{app:provenance}. Compute: 2{,}970 generated clips on one NVIDIA L40S, about 430 GPU-hours.

\ifpreprint
\subsection*{Acknowledgements}
This work is related to, but not part of, the FastVideo project of the Hao AI Lab at UC San Diego, to which the author has contributed. Compute was paid for with AWS cloud credits.
\fi

\bibliography{references}
\bibliographystyle{iclr2027_conference}

\appendix

\section{Per-run scores}

\begin{table}[H]
\centering\small
\caption{Official Physics-IQ scores per run (Verified / Original).}
\begin{tabular}{@{}lcccc@{}}
\toprule
Arm & Run 1 & Run 2 & Run 3 & Run 4 \\
\midrule
Wan~2.2 student & 34.04 / 32.16 & 33.58 / 31.49 & 34.45 / 32.86 & 33.28 / 30.90 \\
Wan~2.2 teacher & 33.38 / 30.28 & 32.24 / 28.45 & 33.84 / 31.13 & 33.30 / 30.98 \\
Wan~2.1 teacher, shift 5.0 & 26.43 / 22.59 & 27.29 / 23.17 & -- & -- \\
Wan~2.1 teacher, shift 3.0 & 26.86 / 23.41 & 27.90 / 23.87 & -- & -- \\
Wan~2.1 full student & 23.73 / 22.10 & 23.41 / 21.22 & -- & -- \\
Wan~2.1 LoRA student & 28.20 / 26.27 & -- & -- & -- \\
Cosmos3-Nano + PU (public) & 46.03 / 46.54 & 46.09 / 45.86 & 44.38 / 43.98 & 46.95 / 47.20 \\
Physical Registry (public) & 44.05 / 43.85 & 43.62 / 43.42 & 43.50 / 44.09 & 44.83 / 44.76 \\
\bottomrule
\end{tabular}
\end{table}

\begin{table}[H]
\centering\small
\caption{Wan~2.2 Verified sub-scores, mean $\pm$ SD over 4 runs.}
\begin{tabular}{@{}lcccc@{}}
\toprule
Arm & Spatial IoU & Spatiotemporal IoU & Weighted spatial IoU & MSE \\
\midrule
Student & $52.09 \pm 0.82$ & $21.45 \pm 0.48$ & $29.95 \pm 0.69$ & $31.86 \pm 0.33$ \\
Teacher & $48.70 \pm 0.62$ & $24.58 \pm 1.14$ & $28.73 \pm 1.10$ & $30.75 \pm 0.55$ \\
\bottomrule
\end{tabular}
\end{table}

\section{Run-level sensitivity}
\label{app:twostage}

\begin{table}[H]
\centering\small
\caption{95\% CIs resampling setups only (main text) and resampling setups and, within each, runs. When both arms have the same runs, run indices are drawn jointly, preserving the seed matching; when run sets differ (1 v 2), each arm's runs are drawn independently, so the seed pairing of the shared first run is not used. SE ratio: bootstrap SE with run resampling over SE without; interval widths change by somewhat different ratios.}
\begin{tabular}{@{}lcccc@{}}
\toprule
Contrast & $\Delta$ & Setups only & Setups and runs & SE ratio \\
\midrule
Wan~2.2 student $-$ teacher (4 v 4) & $+0.65$ & \ci{-1.04}{+2.28} & \ci{-1.18}{+2.37} & 1.09 \\
Wan~2.1 full student $-$ teacher (2 v 2) & $-3.29$ & \ci{-6.30}{-0.20} & \ci{-6.36}{-0.19} & 1.03 \\
Wan~2.1 full student $-$ teacher, shift 3 (2 v 2) & $-3.81$ & \ci{-6.80}{-0.77} & \ci{-6.89}{-0.73} & 1.03 \\
Wan~2.1 teacher shift 3 $-$ shift 5 (2 v 2) & $+0.52$ & \ci{+0.12}{+0.93} & \ci{+0.02}{+1.03} & 1.26 \\
Wan~2.1 LoRA $-$ full student (1 v 2) & $+4.63$ & \ci{+3.42}{+5.98} & \ci{+3.33}{+6.07} & 1.08 \\
Wan~2.1 LoRA student $-$ teacher, shift 3 (1 v 2) & $+0.82$ & \ci{-2.37}{+4.22} & \ci{-2.41}{+4.25} & 1.03 \\
\bottomrule
\end{tabular}
\end{table}

\noindent Nested resampling can count some within-setup variation twice, since each setup's seed-averaged difference already carries it, so these intervals may be conservative. To use the seed pairing that the 1 v 2 rows discard, we also compare the LoRA student with run 1 of the other Wan~2.1 arms, where all share seeds (setup bootstrap): LoRA $-$ full student $+4.47$ \ci{+3.16}{+5.99}; LoRA $-$ teacher, shift 3.0 $+1.34$ \ci{-2.11}{+5.06}; LoRA $-$ teacher, shift 5.0 $+1.77$ \ci{-1.71}{+5.53}. The contrast classifications match those from all available runs.

\section{Checkpoints and software}
\label{app:provenance}

\begin{table}[H]
\centering\small
\caption{Weights. Revision: the repository's latest commit on or before our download, which was still its latest revision when verified on 5 December 2026. SHA-256 from the Hugging Face LFS metadata, matching our local copies (first 16 hex digits; files listed below; full hashes in the code release).}
\resizebox{\linewidth}{!}{%
\begin{tabular}{@{}llll@{}}
\toprule
Hugging Face repository & Revision & File & SHA-256 \\
\midrule
\texttt{Wan-AI/Wan2.2-I2V-A14B} & \texttt{206a9ee1b7bf} & all & -- \\
\texttt{lightx2v/Wan2.2-Distill-Loras} & \texttt{57adea585d1d} & high-noise LoRA (a) & \texttt{887c3bdeb74e8385} \\
 & & low-noise LoRA (b) & \texttt{8833bd4fd7c8eabe} \\
\texttt{Wan-AI/Wan2.1-I2V-14B-480P} & \texttt{6b73f84e6637} & all & -- \\
\texttt{lightx2v/Wan2.1-I2V-14B-480P-} & \texttt{9bedb7ceaf40} & full model (c) & \texttt{12869d6856085d97} \\
\quad\texttt{StepDistill-CfgDistill-Lightx2v} & & LoRA (d) & \texttt{8833bd4fd7c8eabe} \\
\bottomrule
\end{tabular}}
\end{table}

\noindent Files: {\scriptsize
(a) \texttt{wan2.2\_i2v\_A14b\_high\_noise\_lora\_rank64\_lightx2v\_4step\_1022.safetensors}\\
(b) \texttt{wan2.2\_i2v\_A14b\_low\_noise\_lora\_rank64\_lightx2v\_4step\_1022.safetensors}\\
(c) \texttt{distill\_models/distill\_model.safetensors}\\
(d) \texttt{loras/Wan21\_I2V\_14B\_lightx2v\_cfg\_step\_distill\_lora\_rank64.safetensors}}

\medskip
Files (b) and (d) are byte-identical; their full SHA-256 is
\begin{center}\footnotesize\texttt{8833bd4fd7c8eabebf0bc8ee5cfaf47f4f310ce116928a02c1adf8941dd4b0f1}\end{center}
We re-hashed the local copies used in our runs (files (a)--(d)) after the experiments; all four match the hosted hashes, so (b) and (d) were also byte-identical as used. Both Wan~2.1 student files have been unchanged in their repository since July 2025. LoRAs are applied at strength 1.0 and merged into the weights before inference.

\paragraph{LoRA tensors.} The shared file holds 1{,}749 tensors: 487 rank-64 pairs and 775 bias and normalization offsets. Comparing safetensors headers (names and shapes), every tensor matches a parameter of Wan2.1-I2V-14B-480P. Against the Wan~2.2 low-noise expert, 1{,}459 match and none has a shape conflict; the other 290 (82 rank-64 pairs and 126 offsets) adapt Wan~2.1's CLIP image branch (\texttt{img\_emb}, \texttt{k\_img}, \texttt{v\_img}), which Wan~2.2 does not have. The file's tensor layout matches the Wan~2.1 architecture, consistent with LightX2V's statement that its Wan~2.2 low-noise expert reuses the Wan~2.1 LoRA~\citep{lightx2v2026moe}. LightX2V's load logs agree. In our Wan~2.1 LoRA run it applied 1{,}262 of 1{,}262 adjustments (487 pairs plus 775 offsets). In every Wan~2.2 student run it applied 1{,}054 of 1{,}262 from this file to the low-noise expert, reporting 290 unused tensors, and 1{,}095 of 1{,}095 from the high-noise LoRA. The 208 unapplied adjustments are exactly those of the image-branch tensors.

\paragraph{Software.} LightX2V \texttt{58b8e25}; PyTorch 2.14.1 with CUDA 12.6, as reported by the inference environment during the runs; Physics-IQ scorer \texttt{3aa1141}, with prompts from its \texttt{descriptions\_base.csv} (SHA-256 \texttt{20ffd208acc0b0f5}\ldots). Analysis code: \codelink\ifpreprint{} (commit \texttt{31dcbe0})\fi.

\section{Runtime}
\label{app:runtime}

\begin{table}[H]
\centering\small
\caption{Wall time per clip on one L40S with block-wise CPU offload, including text and image encoding, VAE decoding and trimming (median and interquartile range over all clips of all runs).}
\begin{tabular}{@{}lccc@{}}
\toprule
Arm & Clips & Median (s) & IQR (s) \\
\midrule
Wan~2.2 teacher & 792 & 806.1 & 786.4--826.8 \\
Wan~2.2 student & 792 & 162.9 & 144.1--181.3 \\
Wan~2.1 teacher, shift 5.0 & 396 & 717.3 & 716.8--718.0 \\
Wan~2.1 teacher, shift 3.0 & 396 & 717.5 & 716.9--721.3 \\
Wan~2.1 full student & 396 & 44.5 & 44.4--44.7 \\
Wan~2.1 LoRA student & 198 & 117.0 & 102.8--130.5 \\
\bottomrule
\end{tabular}
\end{table}

Speed-ups over the shift-5.0 40-step teacher (ratio of medians): 4.9$\times$ for the Wan~2.2 student, 16.1$\times$ for the Wan~2.1 full student and 6.1$\times$ for the Wan~2.1 LoRA student. These depend on our offloading setup and are not general claims about the models.

\section{Definitions}

\paragraph{Paired setup bootstrap.} For arms $A$ and $B$, let $d_s$ be the mean over the three views of setup $s$ of the per-clip Verified score of $A$ minus that of $B$, each averaged over the arm's runs. The contrast is $\bar d = \frac{1}{66}\sum_s d_s$, which equals the difference of the official scores. Its CI is the 2.5th--97.5th percentile of $\bar d$ over 10{,}000 resamples of the 66 setups with replacement (seed 0).

\paragraph{Design effect.} The variance of an entry's mean under the setup bootstrap divided by its variance when the 198 clips are resampled independently; the effective sample size is $198$ divided by the design effect.

\paragraph{CI half-width and detectable difference.} With $\widehat{\mathrm{SE}}$ the bootstrap standard deviation of a paired difference, the normal-approximation 95\% CI half-width is $1.96\,\widehat{\mathrm{SE}}$ and the difference detectable with 80\% power at a two-sided 5\% level is $(1.96 + 0.84)\,\widehat{\mathrm{SE}}$. Percentile intervals can be asymmetric, so both are approximations.

\paragraph{Motion statistics.} From each binary mask video (downscaled $4\times$): moving area is the share of pixels that move in any frame; a frame moves when at least 0.1\% (robustness check: 1\%) of its pixels do; onset, last moving frame and number of moving frames follow from that.

\section{Analysis plans and amendments}
\label{app:prereg}

Each analysis plan was committed before the data it governs; later changes were added as dated amendments, never by editing earlier rules. Commits were made in a private repository, so their dates are author dates, not independent timestamps. The plans, with their full amendment logs, are in the code release.

\begin{table}[H]
\centering\small
\begin{tabular}{@{}lp{0.62\linewidth}@{}}
\toprule
Date (commit) & Fixed before the data it governs \\
\midrule
2026-11-07 (\texttt{e1b7528}, \texttt{c908ba6}) & Wan~2.2 plan: arms, primary contrast (student vs 40-step teacher), setup bootstrap, smallest effect 2.0, three-way reading, a two-arm first stage. \\
2026-11-09 (\texttt{2558b58}) & After the inconclusive first run, before any run-2 data: runs 2--4 for both arms (four in total, whatever they show); the location-vs-timing test on runs 2--4 only, using 97.5\% CIs. \\
2026-11-23 (\texttt{5f5c500}) & Phase 2: Wan~2.1 comparison (2 runs per arm), motion analysis, precision study. \\
2026-11-23 (\texttt{ddf1564}) & Before the Wan~2.1 runs: smoke-test observation (the teacher zooms out) and the motion-threshold robustness check. \\
2026-11-27 (\texttt{fee15cf}) & After seeing the main Wan~2.1 point estimate, before their data: the shift-3.0 teacher and the LoRA student, as sensitivity analyses. \\
\bottomrule
\end{tabular}
\end{table}

Not specified in advance: the run-level sensitivity analysis and the run-1-only LoRA contrasts (Appendix~\ref{app:twostage}), the 80\%-power figure, the runtime table, the checkpoint hashes, the LoRA tensor check, the six-pair precision medians and the real-video rows of Figure~\ref{fig:examples}, all added in response to three rounds of pre-submission review.

\end{document}